\documentclass[journal]{IEEEtran}
\usepackage[T1]{fontenc}
\usepackage{cite}
\usepackage{graphicx}
\usepackage{url}
\usepackage[hidelinks]{hyperref}

\makeatletter
\newcommand{\tightpar}{\looseness=-1 }\AddToHook{para/begin}{\tightpar}

\def\@IEEEinterspaceratioM{0.28}\def\@IEEEinterspaceMINratioM{0.21}
\newcommand{\expandfont}[4]{{\fontencoding{T1}\fontfamily{ptm}\fontseries{#1}\fontshape{#2}\fontsize{#3}{#4}\selectfont
  \pdffontexpand\font 20 25 5 autoexpand}}
\AtBeginDocument{\expandfont{m}{n}{10}{12}\expandfont{m}{it}{10}{12}\expandfont{b}{n}{9}{10}\expandfont{m}{n}{8}{9}\expandfont{m}{it}{8}{9}}
\def\section{\@startsection{section}{1}{\z@}{1.8ex plus 0.8ex minus 0.8ex}{0.5ex plus 0.4ex}{\let\tightpar\relax\normalfont\normalsize\centering\scshape}}
\def\subsection{\@startsection{subsection}{2}{\z@}{1.3ex plus 0.8ex minus 0.5ex}{0.3ex plus 0.3ex}{\let\tightpar\relax\normalfont\normalsize\itshape}}
\makeatother
\IEEEaftertitletext{\vspace{-2.5\baselineskip}}

\begin{document}

\title{Wireless AI for Science:\\ Toward a New Paradigm for Wireless Research}
\author{Jie Xu,~\IEEEmembership{Fellow,~IEEE}, Zixiang Ren,~\IEEEmembership{Member,~IEEE}, Yuan Guo,~\IEEEmembership{Member,~IEEE}, and Rui Zhang,~\IEEEmembership{Fellow,~IEEE}}
\maketitle

\begin{abstract}
Artificial intelligence (AI) for science (AI4Science) has recently achieved great success in mathematics, physics, chemistry, biology, and materials science, in which large language model (LLM) agents have been progressively exploited for tasks ranging from literature search and hypothesis formulation to autonomous experimentation. These advances bring new opportunities for wireless research and motivate a new paradigm termed Wireless AI4Science, which comprises two complementary directions. The first direction is Science of Wireless Systems, in which wireless systems are the subject of scientific inquiry and LLM agents are exploited to propose hypotheses, prove theorems, and design and execute experiments in areas such as channel modeling, information theory, signal processing, and hardware design. The second direction is Science through Wireless Systems, in which wireless systems serve as instruments of scientific discovery and LLM agents exploit the distributed sensing and edge computing capabilities of wireless networks to conduct experiments in the physical world. This article introduces the basics of Wireless AI4Science and the roles of LLM agents, discusses the above two directions with representative examples, and points out open challenges for future research.
\end{abstract}

\section{Introduction}
\label{sec:I}

\IEEEPARstart{R}{ecently,} artificial intelligence (AI) for science (AI4Science) has received extensive research attention. With the rapid development of large language models (LLMs), LLM agents have been increasingly employed to formulate scientific hypotheses, design experiments, and interpret the results in various disciplines such as biology, chemistry, and materials science (see, e.g., \cite{r1}). As such, LLM agents have the potential to accelerate scientific discovery by iteratively generating, testing, and refining scientific hypotheses and research methods.

On the other hand, wireless technologies have had a profound impact on modern society by providing ubiquitous connectivity and enabling a wide variety of sensing applications. It is envisioned that future sixth-generation (6G) wireless networks will integrate communication, sensing, computing, and AI. In particular, integrated sensing and communication (ISAC) enables wireless networks to perceive the physical environment by exploiting radio signals, while distributed computing and AI facilitate the large-scale deployment and operation of digital and embodied AI agents. Given the above advances in AI4Science and wireless technologies, two interesting questions naturally arise: \emph{How can LLM agents be exploited to advance scientific discovery in wireless research? How can wireless systems, in turn, be exploited by LLM agents to facilitate scientific discovery in other disciplines?}

For the former question, wireless research is particularly well suited to LLM agent-driven scientific discovery due to the following two main reasons. First, mathematical analysis provides a rigorous means of verifying many scientific conjectures in wireless research. One example from information theory is the capacity of a wireless channel, which can be established by deriving an achievable rate and a matching upper bound. Similarly, a scheduling rule in wireless resource allocation can be proved optimal by showing that the resulting allocation satisfies the optimality conditions of the underlying optimization problem. Second, simulations and experiments offer diverse and complementary means of validating scientific hypotheses in wireless research. For instance, an LLM agent can invoke a ray-tracing simulator to evaluate the performance of communication and sensing algorithms under various propagation conditions, and then design experiments using software-defined radios to investigate the causes of discrepancies between simulated and measured results. In view of these strengths, initial attempts have been made to deploy LLM agents as autonomous researchers in wireless communications. WARA was developed in \cite{r23} as an LLM agent system that automates wireless optimization research. Built upon WARA, WiScientist \cite{r6} couples an LLM coding agent with an independent research harness to autonomously conduct wireless studies across 6G topics, in which every reported result is traceable to its underlying computation and reproducible by code re-execution. In parallel, the AI Telco Engineer \cite{r7} employs LLM-driven evolutionary search to discover wireless communication algorithms.

For the latter question, the ubiquitous deployment of wireless infrastructure provides a unique opportunity to observe and investigate physical phenomena at different spatial and temporal scales. In particular, the wider signal bandwidths of millimeter-wave (mmWave) and terahertz (THz) systems enable finer range resolution, while their shorter wavelengths enable finer angular resolution for a given physical antenna aperture. The resulting sensing capabilities can be exploited in various scientific disciplines, e.g., for respiration monitoring and fall detection in healthcare, as well as for the sensing of rainfall, humidity, and air pollutants in atmospheric and environmental sciences \cite{liu2022}. Furthermore, LLM agents can be integrated with wireless sensing and edge computing to adaptively design and conduct scientific experiments. For example, an LLM agent can build upon the rainfall monitoring discussed in \cite{liu2022}, which exploits mmWave cellular links. Suppose that a given link experiences the same attenuation under two hypothesized spatial distributions of rainfall. In this case, the LLM agent can identify other links over which the two distributions are expected to result in significantly different attenuations, and coordinate with the network controller to collect the corresponding measurements. The agent can then utilize the new measurements to refine the hypotheses and determine which links to measure next. Thus, LLM agents can facilitate scientific discovery by closing the loop between hypothesis generation, experimental design, and hypothesis verification.

Motivated by the above, this article introduces the concept of \textbf{Wireless AI4Science}, which refers to the use of LLM agents to advance the scientific understanding of both the fundamental principles governing wireless systems and the physical phenomena observable through wireless signals. Depending on the role of wireless systems in scientific discovery, Wireless AI4Science comprises the following two complementary research directions.

\begin{itemize}[\setlength{\IEEElabelindent}{0pt}\setlength{\itemsep}{0pt}]
  \item \textbf{Science of Wireless Systems}, in which wireless systems are the subject of scientific inquiry and LLM agents are exploited to discover, model, and validate the fundamental principles.
  \item \textbf{Science through Wireless Systems}, in which wireless systems serve as instruments of scientific discovery and LLM agents are exploited to formulate scientific hypotheses, coordinate wireless measurements, and interpret the observations to advance scientific understanding in other disciplines.
\end{itemize}

This article presents an overview of this emerging topic of Wireless AI4Science. In the following, Section~\ref{sec:II} introduces the basics of Wireless AI4Science, including its research process and its relationship with AI4Science and conventional Wireless AI. Then, Sections~\ref{sec:III} and~\ref{sec:IV} present Science of Wireless Systems and Science through Wireless Systems, respectively. Section~\ref{sec:V} points out open challenges and future research directions. Finally, we conclude this article in Section~\ref{sec:VI}.

\begin{figure*}[!t]
  \centering
  \includegraphics[width=\textwidth]{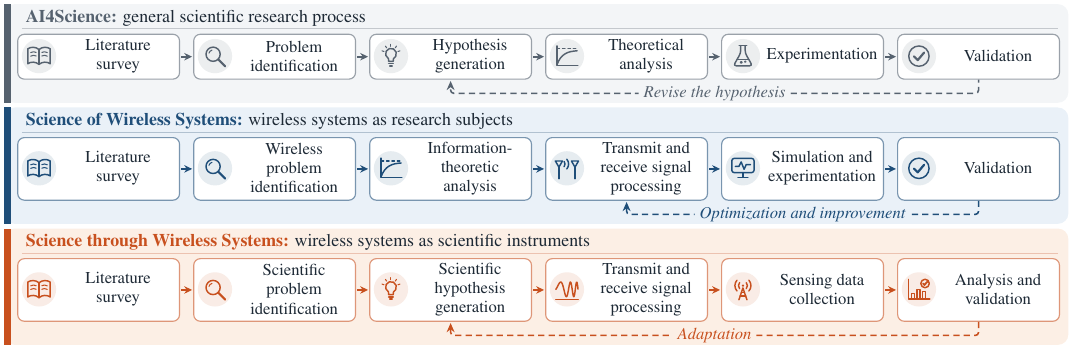}
  \caption{The scientific research process and the two complementary directions of Wireless AI4Science.}
  \label{fig:process}
\end{figure*}

\section{Basics of Wireless AI4Science}
\label{sec:II}

\subsection{Research Process of Wireless AI4Science}
\label{sec:II-A}

The upper part of Fig.~\ref{fig:process} shows the general research process of AI4Science, including Wireless AI4Science, with the assistance of LLM agents. Specifically, an LLM agent can first conduct a literature survey on a given research topic to identify open research problems and formulate scientific hypotheses. It can then derive testable predictions via theoretical analysis and validate them via simulations and experiments. If the simulation or experimental results are inconsistent with these predictions, the agent can revisit the underlying assumptions, refine the hypotheses, and design new experiments for further validation. As illustrated in Fig.~\ref{fig:process}, the above research process can be applied to the two complementary directions of Wireless AI4Science, which differ in the role of wireless systems in scientific inquiry.

For \emph{Science of Wireless Systems}, wireless systems are the subject of scientific inquiry. In this case, LLM agents can be employed to identify open research problems, discover underlying wireless propagation mechanisms, and characterize the fundamental performance limits of wireless communication and sensing systems. Furthermore, they can exploit the mathematical structures of the associated design problems to develop transmit and receive signal processing algorithms. By iteratively refining and validating these algorithms via simulations and experiments, LLM agents can help establish general design principles applicable to different wireless systems and operating conditions.

For \emph{Science through Wireless Systems}, wireless systems instead serve as scientific instruments for observing and investigating physical phenomena. In this case, LLM agents can be employed to formulate scientific hypotheses concerning, e.g., material properties, atmospheric conditions, environmental dynamics, and human motion. To test these hypotheses, they can determine which measurements to collect via wireless sensing and then analyze the collected data. Furthermore, LLM agents can adaptively adjust the transmit and receive signal processing methods based on the measurement results, so as to improve the measurement accuracy and acquire additional observations that help distinguish among competing hypotheses.

It is worth noting that the above two research directions can benefit each other in certain applications. On the one hand, advances in the understanding and design of wireless systems can enhance their sensing capabilities, and thus facilitate scientific discovery in other disciplines. On the other hand, scientific findings from these disciplines can provide new insights into the modeling and design of wireless systems. For example, a fifth-generation (5G) base station (BS) can operate as a radar interferometer to monitor traffic-induced vibrations of a bridge deck. In this example, wireless researchers can investigate which reference beams suffice to separate the motion of the bridge deck from that of the BS mast. Structural engineers can then utilize the motion-compensated echo signals to examine whether an observed spectral peak corresponds to a vibration mode of the bridge. In turn, a discrepancy between the predicted and measured responses of a reflector excluded from the motion compensation procedure may reveal deficiencies in the wireless sensing model and motivate its further refinement.

\leavevmode\looseness=0 LLM agents play an important role in Wireless AI4Science. Specifically, they can collaborate with human researchers at individual stages of the research process to accelerate scientific discovery. In theorem proving, an LLM agent can test an intermediate conjecture by searching for counterexamples. In algorithm design, an LLM agent can generate candidate algorithms by combining existing techniques, and then iteratively refine them by exploiting the numerical feedback from simulations. Moreover, LLM agents can be employed throughout the entire research process, thus enabling end-to-end automated wireless research. Given a research topic, WARA \cite{r23} and WiScientist \cite{r6} autonomously conducted a literature survey, formulated research problems, developed solutions, performed simulations, and drafted and revised research manuscripts.

\subsection{Comparison with AI4Science and Conventional Wireless AI}
\label{sec:II-B}

To further clarify the scope of Wireless AI4Science, we compare it with general AI4Science and conventional Wireless AI, which has been extensively investigated over the past decade.

\emph{AI4Science} is an interdisciplinary research field that develops and applies AI methods to advance scientific discovery by assisting human researchers in various stages of scientific inquiry or automating these stages, ranging from problem identification and hypothesis generation to theoretical analysis, experimentation, and validation. Wireless AI4Science can thus be viewed as a branch of AI4Science in which wireless systems serve as either the subject or the instrument of scientific inquiry.

\leavevmode\looseness=0 \emph{Conventional Wireless AI} focuses on designing and applying specialized AI models, such as neural networks, to improve the performance of wireless systems, or on enabling efficient AI training and inference over wireless networks. By contrast, Wireless AI4Science exploits emerging LLM agents to accelerate or automate scientific discovery involving wireless systems, including the development of novel signal processing and AI algorithms. In this sense, Wireless AI4Science represents a natural evolution of conventional Wireless AI enabled by recent advances in LLM agents.

\section{Science of Wireless Systems}
\label{sec:III}

In this section, we focus on \emph{Science of Wireless Systems}. We first discuss how LLM agents can accelerate research in channel modeling, information theory and coding, signal processing and optimization, and hardware design. Then, we illustrate how LLM agents can autonomously conduct end-to-end research on a given topic, from problem formulation to manuscript preparation.

\subsection{Channel Modeling}
\label{sec:III-A}

Channel modeling characterizes how the propagation environment affects the amplitudes, delays, and angles of arrival of the received multipath components, and thus provides the basis for designing wireless communication and sensing systems. While \emph{conventional channel modeling} approaches include statistical modeling and deterministic ray tracing, the concept of \emph{channel knowledge map} (CKM) has recently been introduced as a site-specific channel representation that associates transmitter and receiver locations with the corresponding channel knowledge \cite{r17}. These advanced channel modeling methods can facilitate \emph{channel estimation and prediction}, which are essential for beamforming design, resource allocation, and other wireless communication and sensing tasks. However, accurate channel modeling and CKM construction typically require substantial manual effort, as deployment at a new site may entail scene reconstruction, additional channel measurements, and model recalibration.

LLM agents can accelerate these steps, since most of them are performed with software tools and the resulting model can be tested against held-out measurements. For instance, an LLM agent can use advanced AI models (e.g., GPT-6.3 Astra) and three-dimensional (3D) reconstruction techniques to generate finer 3D scenes, and then refine the material parameters to reduce the discrepancies between the ray-traced and measured signal powers. For \emph{CKM construction}, an LLM agent can select and configure a suitable method among various candidates, such as spatial interpolation, generative AI, and wireless radiance fields \cite{r17}. Then, the LLM agent can coordinate the collection of channel measurements, validate the constructed CKM at held-out locations, and request additional measurements where the validation error is largest.

Since learning-based CKM construction and channel prediction rely on AI models, the development of these models can also be delegated to a coding agent. Specifically, the coding agent can modify the neural network architecture, loss function, and training data, and retain only the modifications that reduce the error at validation sites, while reserving entire sites for the final test.

\subsection{Information Theory and Coding}
\label{sec:III-B}

Information theory characterizes the fundamental performance limits of wireless systems, such as the capacity of a fading channel and the capacity region of a multiuser channel. It also guides the design of channel codes that approach these limits. Conventionally, establishing such a limit requires an achievable scheme and a matching converse bound, both of which rely on the insight of experienced researchers. As a result, some of these limits have remained unknown for decades. LLM agents are particularly suited to this area, since a proof can be formalized and checked by a proof assistant such as Lean,\footnote{\url{https://lean-lang.org}} a counterexample can be confirmed by exact computation, and the minimum distance of a code of moderate dimension can be determined exactly. As such, an agent can generate a large number of candidates, while a program independent of the agent rejects the incorrect ones.

For the characterization of \emph{performance limits}, LLM agents have assisted researchers in proving the long-standing Courtade--Kumar conjecture \cite{r18}. This conjecture considers independent and uniform bits transmitted over a binary symmetric channel, and states that among all Boolean functions of these bits, a function that returns any single bit maximizes the mutual information with the channel outputs. Specifically, the LLM agents found counterexamples to an auxiliary inequality, and then partitioned the parameter domain and developed interval-arithmetic computations under the proof strategy specified by the researchers. The complete proof, including the numerical certificates for these computations, was verified in Lean.

For \emph{channel coding}, an LLM can be employed to evolve programs that construct codes, while an evaluator scores each program by the properties of the constructed codes, such as the minimum distance. LinCodeEvolve \cite{r20} performed such a search and discovered seven binary linear codes that set new records for the minimum distance at their respective lengths and dimensions, all of which were verified by exhaustive enumeration. Unlike the minimum distance, the block error rate depends on the decoder and the channel in addition to the code. Thus, a discovered code still needs to be evaluated under the decoder and channel model of the target system.

\subsection{Signal Processing and Optimization}
\label{sec:III-C}

\begin{figure*}[!t]
  \centering
  \includegraphics[width=\textwidth]{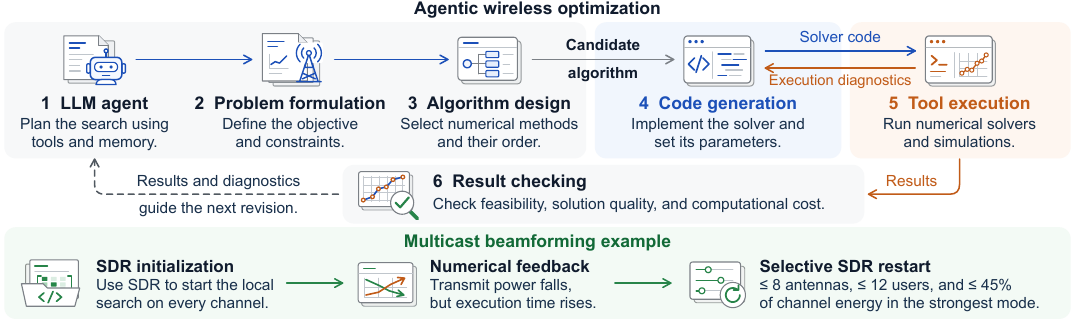}
  \caption{Closed-loop workflow of agentic optimization, adapted from \cite{r13}. The LLM agent formulates the problem, designs the algorithm, generates the code, executes numerical tools, and checks the results, while the results and diagnostics guide the next revision. The bottom row shows a multicast beamforming example.}
  \label{fig:agentic}
\end{figure*}

Signal processing and optimization play a central role in tasks ranging from channel estimation and signal detection to beamforming and resource allocation, which determine how closely a practical wireless system can approach its fundamental performance limits. Conventionally, researchers formulate a design problem, develop an algorithm by exploiting the problem structure, and then refine it via extensive numerical experiments. However, such a manual process requires substantial domain expertise and effort, and thus often restricts the exploration to a few familiar approaches. LLM agents are well suited to accelerating this process, since candidate algorithms are implemented as executable code and tested entirely in software. Therefore, an agent can generate, evaluate, and revise candidate designs in a closed loop. Recent studies have applied this closed loop to discover signal processing algorithms, to design optimization solvers, and to automate the complete workflow from problem formulation to numerical solution.

\emph{Algorithm discovery} by LLM agents offers a new approach to signal processing design, in which candidate algorithms are generated as executable programs and refined based on simulation results. One example is the AI Telco Engineer \cite{r7}, which employed LLM-driven evolutionary search to explore more than a thousand candidate algorithms for each design task. Specifically, an LLM proposed algorithmic ideas, and coding agents implemented them as programs, whose performance and complexity were then evaluated via link-level simulations. For example, the search yielded equalizers for orthogonal time frequency space (OTFS) modulation that outperformed the best known designs while reducing the computational latency by a factor of 3.6 relative to the strongest baseline \cite{r7}.

\emph{Agentic optimization} \cite{r13} applies the same closed loop to design efficient solvers for wireless optimization problems by integrating reasoning, tool use, and numerical feedback. As shown in Fig.~\ref{fig:agentic}, an LLM agent first formulates the problem, designs a candidate algorithm, generates the solver code, and executes it with numerical tools. The agent then checks the feasibility, solution quality, and computational cost of the results to guide the next revision. Rather than computing the solution itself, the agent utilizes such feedback to decide which numerical methods to invoke, in what order, and under what conditions, since the effectiveness of each method depends on the problem structure and operating conditions. As such, the agent produces a reusable solver that operates on unseen problem instances without LLM inference.

To illustrate agentic optimization, Fig.~\ref{fig:agentic} also shows a representative example of multicast beamforming \cite{r13}, in which a BS minimizes its transmit power subject to a minimum signal-to-noise ratio (SNR) requirement at each user. A natural approach to this NP-hard problem is to initialize successive convex approximation (SCA) with a high-quality point obtained via semidefinite relaxation (SDR). However, such an initialization incurs a considerable computational cost. When the agent applied SDR-based initialization to every channel realization used for algorithm development, the transmit power decreased whereas the execution time increased substantially, and the benefit varied across system configurations. Accordingly, the agent invoked SDR only for small-scale systems whose channel energy is not concentrated in the strongest spatial mode, and similarly restricted additional random initializations to selected system configurations. On held-out channels, the resulting solver reduced the execution time by about 41\% relative to the solver designed by the same LLM without numerical feedback, while attaining a comparable transmit power. Thus, numerical feedback enables the agent to invoke costly numerical methods only where they are beneficial.

Besides algorithm design, LLM agents have also automated the complete workflow of \emph{problem formulation and solution}, from a design task described in natural language to a verified numerical solution. For example, ComAgent \cite{r22} coordinated specialized agents to translate a natural-language description of a simultaneous wireless information and power transfer (SWIPT) system into a sum-rate maximization problem. To solve this problem, the agents selected SDR together with SCA, and then revised the generated code until the solution passed the feasibility checks. With little manual intervention, the agents obtained a design whose sum rate was comparable to that of an expert-designed benchmark. Furthermore, WARA \cite{r23} and WiScientist \cite{r6} introduced end-to-end closed-loop frameworks, which proceed from a given research topic to problem formulation and solution, and then to performance evaluation and manuscript preparation.

\subsection{Hardware Design}
\label{sec:III-D}

Radio-frequency hardware determines the output power, bandwidth, and radiation pattern achievable by a wireless transceiver in practice. Conventionally, a hardware designer iteratively modifies a candidate design and evaluates it with circuit and electromagnetic simulators until the specifications are met. LLM agents can shorten this iterative process by operating the design tools directly. For example, AutoRF \cite{r25} generated metasurface and antenna designs from user-specified requirements by employing LLMs to drive a circuit-model simulator and an electromagnetic simulator in the design search and optimization. Its case studies included fabricated metasurface and antenna prototypes with operating frequencies ranging from 2.4 GHz to the sub-THz band. The same closed loop between an agent and the design tools can also be applied to radio-frequency integrated circuits and superconducting quantum circuits, since both are designed with circuit and electromagnetic simulators.

\begin{figure*}[!t]
  \centering
  \vspace{-3.5pt}\includegraphics[width=\textwidth]{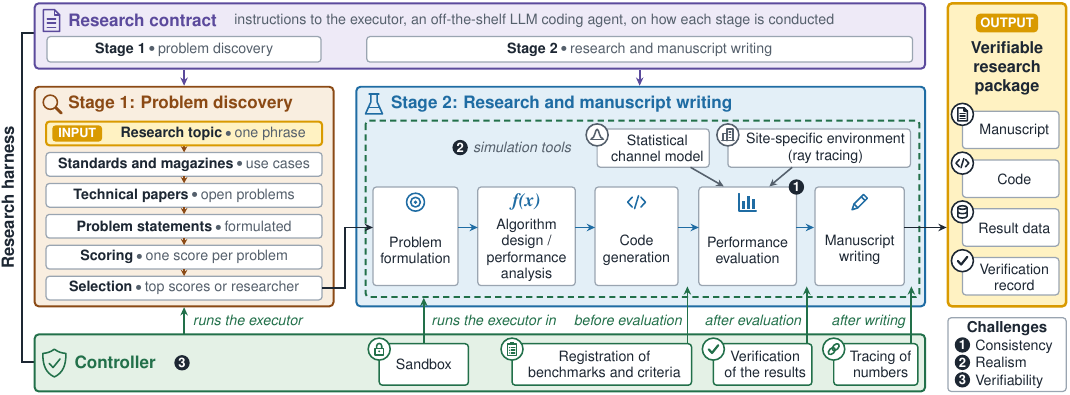}
  \caption{Architecture of WiScientist, adapted from \cite{r6}. The executor is an off-the-shelf LLM coding agent instructed by the research contract, whereas the controller independently verifies the research process and results. The circled numbers indicate where WiScientist addresses the mathematical and physical consistency of the analysis, the realism of the simulation models, and the verifiability of the reported results.}
  \label{fig:wiscientist}
\end{figure*}

\subsection{End-to-End Automated Wireless Research}
\label{sec:III-E}

\leavevmode\looseness=1 End-to-end automated wireless research starts from a research topic and integrates the individual research steps into a single workflow, thereby delivering a complete research package that includes a manuscript and its supporting evidence. To the best of our knowledge, WARA \cite{r23} presented the first end-to-end automated research system for wireless optimization,\footnote{\url{https://github.com/guoyuan-dotcom/WARA_CUHKSZ}} which employed role-specialized agents to propose a research problem on a given topic, formulate and solve the corresponding optimization problem, and prepare the manuscript. Moreover, gate checks within and between the research phases returned inconsistent outputs to the responsible agents for repair. However, the verifiability of the reported results in end-to-end automated research is becoming a new challenge to tackle. Specifically, an LLM-generated manuscript may contain irreproducible numerical results, evaluation criteria adjusted after the outcomes are observed, and derivations contradicting~the~simulation~code.

To address this challenge, WiScientist \cite{r6} was developed as the first end-to-end wireless AI scientist whose studies are verifiable by design,\footnote{\url{https://github.com/guoyuan-dotcom/WiScientist}} in the sense that every reported number is traceable to its underlying computation and reproducible by re-executing the code. As shown in Fig.~\ref{fig:wiscientist}, WiScientist conducts the research via an off-the-shelf LLM coding agent termed the executor, which is governed by a research harness consisting of a research contract and a controller. Starting from a research topic, the executor identifies open problems from standards, magazines, and technical papers, and completes a study on each selected problem. These studies cover both optimization-based system design and performance analysis under statistical channel models or site-specific ray tracing. In the harness, the research contract translates the methodology of wireless research into explicit requirements, such as validating every analytical result through simulations. To ensure verifiability, the controller is implemented as a program independent of the LLM, and enforces the contract by fixing the benchmarks and performance criteria before any evaluation, re-verifying the results once the evaluation is completed, and matching every number in the manuscript against the verified results.

\leavevmode\looseness=0 Across six research topics in 6G, WiScientist completed 40 studies, each proceeding from a problem statement to a complete manuscript in about 1.5 hours. An independent LLM-based reviewer recommended 34 of the resulting manuscripts for acceptance. More importantly, all 40 studies passed the traceability and reproducibility tests. By contrast, the same executor guided by the contract alone completed 35 studies, of which only 17 were reproducible. This comparison shows that written instructions alone are insufficient to ensure reproducibility, and that this issue can be effectively addressed by entrusting verification to an independent controller.

Such end-to-end systems expand the scale of scientific exploration in wireless research. Since LLM agents can complete each study within hours and conduct multiple studies concurrently, the open problems of a research topic can be explored in parallel rather than sequentially. Accordingly, human researchers can shift their effort from executing studies toward proposing and selecting significant problems and explaining the mechanisms behind the reported results.

\section{Science through Wireless Systems}
\label{sec:IV}

In this section, we focus on \emph{Science through Wireless Systems}, in which wireless systems serve as instruments of scientific discovery. The attenuation, delay, and phase shift experienced by wireless signals depend on the physical properties, locations, and motion of the objects in the propagation environment. These dependencies can be exploited to investigate various physical phenomena via wireless signals. Toward this end, ISAC enables widely deployed BSs and access points (APs) to serve as scientific instruments for observing the physical world over large geographical areas and extended periods of time. Furthermore, mmWave and THz systems can achieve finer range and angular resolution for a given physical antenna aperture, thereby extending the scope of scientific applications. In the following, we first discuss representative scientific applications, and then present how LLM agents can automate the corresponding research process.

\begin{itemize}[\setlength{\IEEElabelindent}{0pt}\setlength{\itemsep}{0pt}]
  \item \emph{Materials and engineering sciences.} The pilot signals of an ISAC system can be exploited to reconstruct the spatial distributions of the permittivity and conductivity of a target, thus enabling material identification and characterization \cite{r29}.
  \item \emph{Earth and environmental sciences.} The rain-induced attenuation of mmWave cellular links enables rainfall monitoring across a city \cite{liu2022}. Such spatiotemporal rainfall measurements can be employed to investigate the formation, evolution, and dissipation of rain cells and to characterize the spatial and temporal variations in rainfall intensity.
  \item \emph{Life and health sciences.} The variations in the amplitudes and phases of the received wireless signals can be exploited to monitor human respiration and sleep, as well as to detect falls \cite{liu2022}. These contactless measurements can facilitate long-term studies of human respiratory patterns, e.g., how the respiratory rate and breath-to-breath variability change with physical activity and sleep.
  \item \emph{Transportation and urban sciences.} Cellular networks with sensing capabilities can monitor urban road traffic \cite{liu2022}. The spatiotemporal variations in traffic flows across different road segments can be analyzed to investigate how traffic congestion forms, propagates, and dissipates in transportation networks.
  \item \emph{3D environment reconstruction.} In \cite{r32}, the echoes of 60-GHz communication signals collected at known positions and orientations were jointly processed to reconstruct indoor environments, while LiDAR measurements served as the reference. Such reconstructions can provide site-specific geometric information for ray tracing and facilitate the study of how wireless propagation depends on the spatial distribution of objects \cite{r17}. Moreover, embodied AI agents can utilize these reconstructions to perceive and interact with their surroundings.
\end{itemize}

In the above applications, both the measurement procedure and the underlying physical model are typically specified \mbox{\emph{a priori}}. For wireless sensing, the former specifies, e.g., the transmit waveforms, transmit and receive beams, and sensing time slots, while the latter relates the received signals to the physical quantities of interest. In this case, the research process still relies on human experts to design transmission and reception schemes, analyze measurement data, and formulate and test new hypotheses.

\begin{figure}[!t]
  \centering
  \includegraphics[width=\columnwidth]{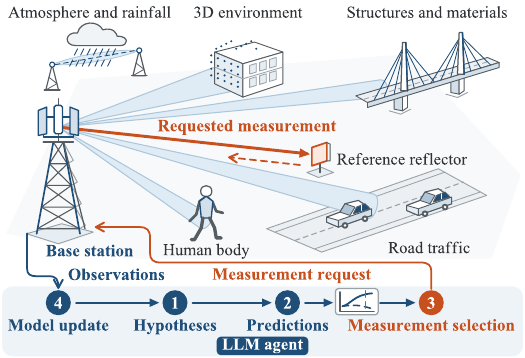}
  \caption{An illustration of proactive wireless sensing with an LLM agent.}
  \label{fig:proactive}
\end{figure}

By contrast, with Wireless AI4Science, LLM agents can autonomously formulate scientific hypotheses, design wireless sensing experiments, and analyze the measurement data to validate and refine these hypotheses, as illustrated in Fig.~\ref{fig:proactive}. The sensing process is thus adaptively adjusted based on the feedback from the collected measurements, which can be processed at the network edge for timely adaptation. Specifically, an LLM agent first formulates competing physical hypotheses for an observation based on the literature and the site information, and predicts the received signals under each hypothesis. It then requests the next measurement by selecting the beam, time slot, frequency band, or node that best separates these predictions relative to the measurement noise. This selection is a sequential experimental design problem. Based on the new measurement, the agent rejects or revises these hypotheses, introduces a new one if none of them fits the data, and determines the next measurement accordingly. As such, both the measurement procedure and the physical model evolve as observations accumulate. We term the above process \emph{proactive wireless sensing} assisted by LLM agents, which can be used in the domains of bridge monitoring, traffic monitoring, rainfall estimation, 3D environment reconstruction, and human sensing, as shown in Fig.~\ref{fig:proactive}.

Nevertheless, proactive wireless sensing remains to be demonstrated. To this end, the network needs to accommodate the measurement requests of the agent within its communication schedule and to record the acquisition time, beam direction, and calibration state of each observation. Furthermore, the conclusions drawn by the agent need to be validated against independent reference measurements, such as those from accelerometers on a bridge.

\section{Open Challenges and Future Directions}
\label{sec:V}

Despite the above progress, Wireless AI4Science is still in its infancy. In this section, we discuss four open challenges common to both research directions.

\subsection{Benchmarks and Datasets for Wireless AI4Science}
\label{sec:V-A}

Despite the recent progress in developing benchmarks for wireless applications \cite{tong2026}, benchmarks and datasets for training and evaluating LLM agents on long-horizon wireless research tasks are still lacking. In particular, each task should be associated with a reference result and an executable evaluator to verify both numerical accuracy and compliance with the experimental protocol. For fair comparison, different agents should be subject to the same LLM usage and runtime budgets, and their developed algorithms should be benchmarked against expert-designed counterparts under identical conditions. Furthermore, LLM agents can be exploited to facilitate large-scale wireless measurement campaigns and generate verifiable scientific tasks from published papers, code, and datasets, as demonstrated by Paper2ALE \cite{luo2026} for the latter.

\subsection{Trustworthiness of AI-Generated Results}
\label{sec:V-B}

Ensuring the trustworthiness of AI-generated results is a fundamental challenge for Wireless AI4Science. For example, the controller of WiScientist \cite{r6} specifies the evaluation criteria prior to experimentation and traces each reported numerical result to its underlying computation. However, reproducibility does not necessarily imply scientific validity, as re-executing the code may also reproduce the underlying modeling errors. It is thus crucial to develop independent verification mechanisms, such as employing proof assistants to verify mathematical proofs, deriving relaxation bounds to assess solution optimality, and exploiting field measurements to validate propagation models. For experimental studies, hypotheses and their predictions should also be specified prior to the corresponding measurements.

\subsection{Human--AI Collaboration}
\label{sec:V-C}

\leavevmode\looseness=0 While LLM agents can automate various research tasks, such as mathematical derivations, algorithm design, and numerical experimentation, human experts remain essential for identifying important research problems, formulating and assessing hypotheses, and interpreting the physical insights underlying the results. They are also ultimately responsible for the research outcomes. An interesting direction is to investigate how to divide research tasks between human experts and LLM agents and adaptively determine when human intervention is needed.

\subsection{Hardware-in-the-Loop Design}
\label{sec:V-D}

Most of the designs discussed in Section~\ref{sec:III} have been validated solely via simulations. As LLM agents substantially accelerate simulation-based research, hardware validation is expected to become a major bottleneck. This motivates hardware-in-the-loop design, in which LLM agents interact with software-defined radios, channel emulators, and test circuits to iteratively refine their designs based on experimental feedback. In particular, it is important to investigate how to select the most informative experiments under a limited experimental budget and exploit the discrepancies between simulations and measurements to calibrate the underlying simulation models. Furthermore, appropriate human authorization and platform-level safety mechanisms are needed to ensure compliance with transmit power and spectrum usage constraints.

\section{Conclusion}
\label{sec:VI}

This article introduced Wireless AI4Science as a new paradigm for wireless research, in which LLM agents advance the scientific understanding of wireless systems and exploit them as instruments of scientific discovery. In the first direction of \emph{Science of Wireless Systems}, we discussed how LLM agents can accelerate research in channel modeling, information theory and coding, signal processing and optimization, and hardware design, and further automate the entire research process from a given topic to a verifiable manuscript. In the second direction of \emph{Science through Wireless Systems}, we discussed how LLM agents can exploit wireless networks with sensing and computing capabilities as adaptive scientific instruments. We also presented open challenges of Wireless AI4Science, including benchmarks and datasets, trustworthiness, human--AI collaboration, and hardware-in-the-loop design, to motivate future work.

\section*{Biographies}
{\footnotesize\setlength{\parindent}{0pt}%
\textbf{Jie Xu} (Fellow, IEEE) is a Professor with the School of Science and Engineering, The Chinese University of Hong Kong, Shenzhen, China.\par
\textbf{Zixiang Ren} (Member, IEEE) is a Postdoctoral Researcher with the Department of Electrical and Computer Engineering, National University of Singapore.\par
\textbf{Yuan Guo} (Member, IEEE) is a Postdoctoral Researcher with the School of Science and Engineering, The Chinese University of Hong Kong, Shenzhen, China.\par
\textbf{Rui Zhang} (Fellow, IEEE) is a Provost's Chair Professor with the Department of Electrical and Computer Engineering, National University of Singapore.\par}

\end{document}